\documentclass[aps,pre,reprint,a4paper,superscriptaddress,showkeys,nofootinbib,floatfix]{revtex4-2}
\usepackage[T1]{fontenc}
\usepackage{lmodern}
\usepackage{microtype}

\usepackage{graphicx}%
\usepackage{amsmath,amssymb,amsfonts}%
\usepackage{xcolor}%
\usepackage{booktabs}%
\usepackage{url}%
\usepackage[colorlinks,allcolors=blue]{hyperref}%

\providecommand{\rhoO}{\rho_{\mathrm{O}}}
\newcommand{\nV}{n_{\mathrm{V}}}          %
\newcommand{\ft}{f_{\mathrm{t}}}          %
\newcommand{\lx}{\ell_x}                  %
\newcommand{\sigb}{\sigma_{\mathrm{b}}^2} %
\newcommand{\Tinf}{T_\infty}              %
\newcommand{\pp}{\varphi_{\mathrm{p}}}    %
\newcommand{\nb}{n_{\mathrm{b}}}          %
\newcommand{\pt}{\varphi_3}               %

\newcommand{\SIcontact}{S1}
\newcommand{\SInum}{S2}
\newcommand{\SIarrays}{S3}
\newcommand{\SIfluid}{S4}
\newcommand{\SIdesc}{S5}
\newcommand{\SIstat}{S6}
\newcommand{\SIsingle}{S7}
\newcommand{\SIwidth}{S8}
\newcommand{\SIsteps}{S9}
\newcommand{\SIsize}{S10}
\newcommand{\SItrap}{S11}
\newcommand{\SIdense}{S12}
\newcommand{\SIcoef}{S13}
\newcommand{\SIexit}{S14}

\makeatletter

\def\p@subsection{}
\makeatother
\begin{document}

\title{Falling grains feel the local order of obstacles, not their
hyperuniformity}
\author{C. Manuel Carlevaro}
\email{manuel@iflysib.unlp.edu.ar}
\homepage{https://orcid.org/0000-0003-3528-7614}
\affiliation{Instituto de F\'isica de L\'iquidos y Sistemas Biol\'ogicos, CONICET--UNLP, Calle 59 No.~789, B1900BTE La Plata, Argentina}
\affiliation{Universidad Tecnol\'ogica Nacional, Facultad Regional La Plata, Centro de Investigaci\'on en Mec\'anica Experimental y
Computacional, Av.~60 esq.~124 s/n, 1923 Berisso, Argentina}

\begin{abstract}
Disordered hyperuniform patterns suppress density fluctuations at large scales, and this hidden order has been proposed as a
way to improve how a medium transports, traps or sorts what moves through it. We use simulations to study how the motion of grains
falling through a two-dimensional array of obstacles depends on the spatial order of the array. At fixed obstacle density, the arrays
range from a triangular lattice to nearly uncorrelated positions. They include stealthy hyperuniform patterns and an equilibrium fluid
that has almost the same pair correlation but is not hyperuniform. The lateral dispersion of single grains is largest in the lattice,
where successive steps are correlated, and smallest in arrays that have only short-range order. Trapping grows with the density of
V-shaped pairs of obstacles. With or without hyperuniformity, fluctuations between arrays decay with the channel width as they would for
independent regions. In dense flow, trapped grains fill the traps and the transmission rises well above its single-grain value, until the
grains jam at high feed rate. For grains of intermediate size, trapped grains gather into piles in stealthy arrays little more than half
as often as in the fluid. This difference persists when long-wavelength density fluctuations are restored in the stealthy arrays, whereas
a local modification of the traps of the fluid removes most of it. The flow is governed by the arrangement of a few neighbouring
obstacles, which can be designed directly.
\end{abstract}


\maketitle

\section{Introduction}
\label{sec:intro}

A grain that falls through an array of fixed obstacles loses energy in collisions, is deflected sideways and may come to rest before it
reaches the bottom. The Galton board is the classical realisation of this process. Its granular versions have been used to study how
dissipative particles disperse and how their exit positions are distributed~\cite{bruno2001,bruno2003,benito2007}, and to mix or
segregate grain species~\cite{benito2008,benito2009,keppler2026}. The elastic board is a reference problem for diffusion in
deterministic systems~\cite{chernov2008}, and an array with shifted rows sorts particles by size~\cite{huang2004}. When many grains fall
together, those that stop become obstacles for the grains that follow, so the array itself evolves. The flow may then clog, as it does at
constrictions~\cite{zuriguel2014} and in obstacle arrays in general~\cite{nguyen2017,peter2018}. Most of these studies place the obstacles
on a lattice or at uncorrelated positions.

Many patterns lie between these two limits. Disordered hyperuniform patterns have no long-range order, yet they suppress density
fluctuations at large scales as a crystal does~\cite{torquato2003,torquato2018}. In stealthy patterns the structure factor $S(k)$ is zero
for every wavenumber below a cutoff~\cite{torquato2015}. These patterns have attracted interest for their wave and transport
properties~\cite{torquato2016,zhang2016,ding2018,aubry2020,maher2022}, and hyperuniform arrays have been reported to pin vortices more
strongly~\cite{lethien2017} and to sort chiral microswimmers better~\cite{su2019} than random ones. It is not clear whether a granular
flow benefits in the same way. A falling grain dissipates its energy in contacts and meets the obstacles one at a time, so it may be
insensitive to a property defined at wavelengths of many obstacle spacings.

Comparing a hyperuniform array with a random one does not answer this question, because the two also differ locally. A stealthy pattern
has more regular neighbour distances and few large holes~\cite{zhang2017}. For transport on spatial networks, part of the difference
between hyperuniform and Poisson patterns has been traced to such local order~\cite{raj2025}. To separate the two contributions we use an
equilibrium fluid of points whose pair potential is fitted so that its pair correlation $g(r)$ follows that of a stealthy pattern over the
first few neighbours. The fluid has the local structure of the stealthy pattern without its hyperuniformity.

We simulate disks that fall under gravity through two-dimensional arrays of circular obstacles, and follow how their dynamics changes with
the order of the array at constant obstacle density. The arrays go from the triangular lattice, through perturbed lattices, stealthy
patterns and the fluid, to random sequential adsorption. For single grains we study dispersion, trapping, fluctuations between arrays,
memory of the trajectory and mixing. We then consider dense flow, in which grains interact and trapped grains modify the array.
Section~\ref{sec:model} describes the model and the arrays, Sect.~\ref{sec:results} presents the results, and Sect.~\ref{sec:discussion}
discusses their implications for hyperuniform media and for the design of obstacle arrays. Technical details, tables and the statistical
analysis are given in the Supplementary Information (SI, Online Resource~3).

\section{Model and methods}
\label{sec:model}

\begin{figure*}[t]
\centering
\includegraphics[width=\textwidth]{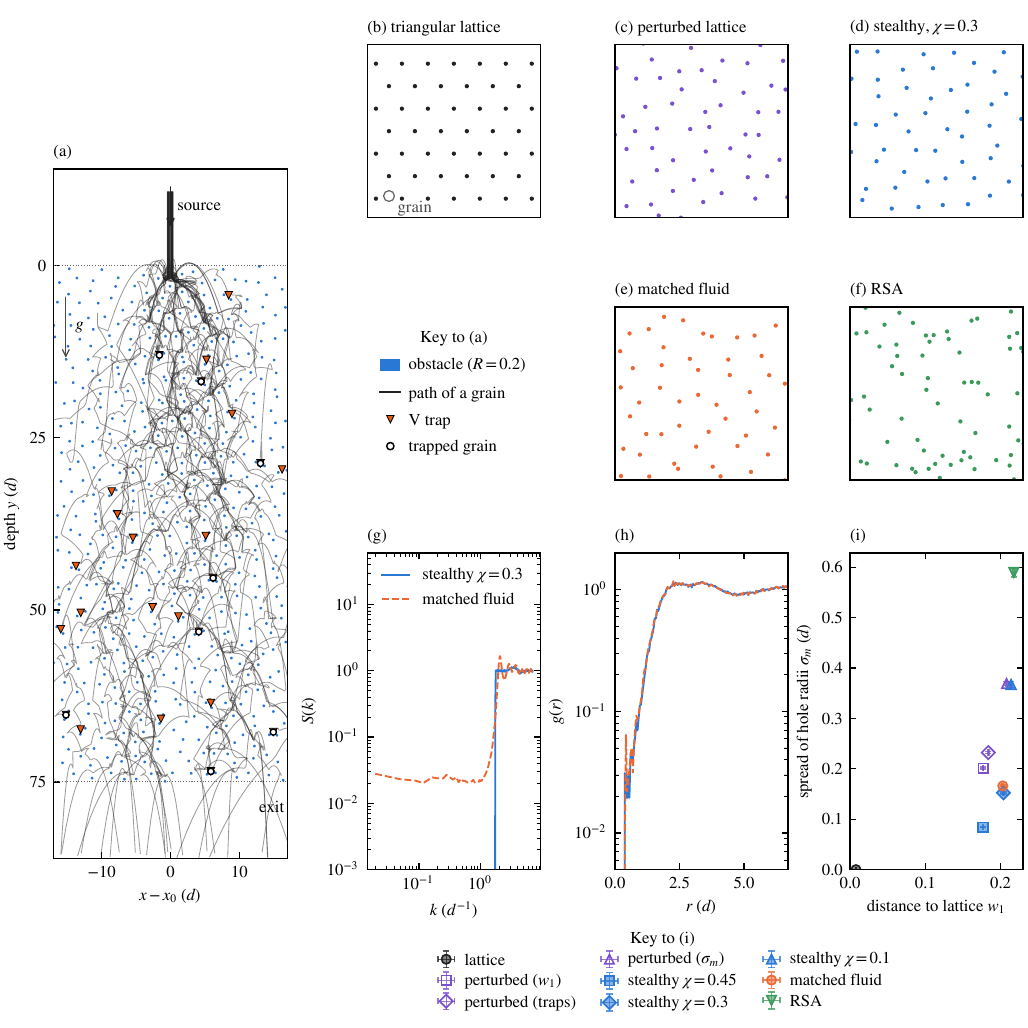}
\caption{Channel and obstacle arrays. (a) Band of obstacles of one stealthy array ($\chi=0.3$, $\rhoO=0.2$), with its V traps
(triangles) and, as an illustration, the paths of 40 non-interacting grains released from one point; white circles are grains that remain
trapped. The depth $y$ increases downwards from the top of the band. (b--f) Portions of $16d\times16d$ of five types of array at
$\rhoO=0.2$, with a grain drawn to scale in (b). (g) Structure factor and (h) pair correlation function of the stealthy pattern with
$\chi=0.3$ and of the matched fluid. (i) The nine types of array at $\rhoO=0.2$ in the plane of the distance to the lattice, $w_1$, and
the spread of hole radii, $\sigma_m$; bars are standard deviations over arrays.}
\label{fig:system}
\end{figure*}

\subsection{Grains and channel}
\label{sec:channel}

Grains are disks of diameter $d$ and mass $m$ that fall under gravity $g$ through a band of fixed circular obstacles of radius $R=0.2d$
[Fig.~\ref{fig:system}(a)]. We take $d$, $m$ and $\sqrt{d/g}$ as units of length, mass and time. The channel is periodic in the horizontal
direction $x$, with a width $L_x\simeq320$ unless stated otherwise, and the band is about $75$ high. We use two obstacle densities,
$\rhoO=0.2$ and $0.1$, for which the mean spacing $a=\rhoO^{-1/2}$ is $2.24$ and $3.16$. A grain fits between two obstacles only if their
centres are farther apart than $2R+d=1.4$.

The equations of motion are integrated with the rigid-body engine Box2D~3.2\footnote{\url{https://box2d.org}, built in double
precision and modified to resolve the contacts between grains across the periodic boundary (SI, Sect.~\SInum).}, with a time step of $10^{-3}$. Grains rotate, and contacts are hard. The normal restitution $e=0.5$ and the Coulomb friction
$\mu=0.3$ are the same for grain--obstacle and grain--grain collisions. We compared the model with two experiments (SI,
Sect.~\SIcontact). For single disks on the board of \citet{bruno2003} it gives the mean descent velocity within about 15\%, but a transient
mean square lateral displacement 1.5 times the measured one. For the 16-bin board of \citet{keppler2026}, without adjusting parameters, it
reproduces the exit distribution except in the two bins next to the side walls, which receive too many grains. The model thus spreads
grains somewhat more than the experiments. For this reason we base our conclusions on comparisons between arrays simulated under the same
conditions, and we repeat the main ones with other values of $e$ and $\mu$ (Sect.~\ref{sec:discussion}).

\textbf{Single grains.} In the dilute limit grains do not interact with each other. They are released at rest above the band at
uniformly distributed positions $x$. A grain that remains in the band after a time $2000$, some twenty times the typical transit
time, is counted as trapped. We record the time and the lateral displacement $\Delta x$ at the first crossing of a set of depths $y$.

\textbf{Dense flow.} Grains interact, and $2500$ of them enter at rest at the top at a constant feed rate $\Phi$ (grains per unit time and
width). Grains that stop inside the band are not removed. They stay as additional obstacles, which later impacts can dislodge. The run
ends when all grains are at rest or no grain has left for a long time. We vary the grain diameter $d'$ by rescaling the array by $1/d'$,
and express $\Phi$ in the units of the simulated grain.

\subsection{Obstacle arrays}
\label{sec:arrays}

We compare nine types of array at each density [Fig.~\ref{fig:system}(b--f)]:
\begin{itemize}
  \item The triangular lattice, with horizontal rows.
  \item Three perturbed lattices, obtained by displacing each site at random. Each displacement amplitude is chosen so that the array
  shares one structural property with a stealthy pattern: the distance to the lattice $w_1$, the spread of hole radii $\sigma_m$, or the
  number of V traps (all defined below). These arrays are hyperuniform, with $S(k)\propto k^2$ at small $k$~\cite{torquato2018}.
  \item Three stealthy hyperuniform patterns~\cite{torquato2015}, with $S(k)=0$ for $0<k\le K$ and stealthiness $\chi=0.1$, 0.3
  and 0.45, where $\chi$ is the fraction of constrained degrees of freedom. They are disordered, and their short-range order increases with
  $\chi$. We generate them by minimising a collective-coordinate energy from random initial positions~\cite{hyperuniform2d2026}.
  \item The matched fluid, described below.
  \item Random sequential adsorption (RSA) of the obstacles without overlap, which at these densities is close to a Poisson pattern.
\end{itemize}
Each type is represented by 30 independent realisations, except the lattice, which is unique. All patterns are periodic in both
directions when generated. Unless we say otherwise, ``the stealthy pattern'' is the one with $\chi=0.3$.

The matched fluid is an equilibrium fluid of points with hard core $2R$ and a pair potential of range $3a$. The potential is determined by
iterative Boltzmann inversion~\cite{reith2003} followed by inverse Monte Carlo~\cite{lyubartsev1995} so that $g(r)$ reproduces that of the
stealthy pattern [Fig.~\ref{fig:system}(h)]. The two functions agree to 2--3\%, and so do the mean distance to the nearest neighbour, the
number of passages narrower than a grain and the number of V traps. The two patterns differ at long wavelengths
[Fig.~\ref{fig:system}(g)], where $S(k)$ vanishes below $K$ in the stealthy pattern and tends to a finite value, $S(0)\simeq0.024$, in the
fluid. This value is still small compared with that of a Poisson pattern, $S(0)=1$, which the RSA arrays approach. RSA cannot itself serve
as a reference with the same local structure, because its single parameter does not allow $g(r)$ to be matched (SI, Sect.~\SIfluid).

\subsection{Measures of local order}
\label{sec:descriptors}

We characterise the geometry of the holes between obstacles with persistent homology~\cite{edelsbrunner2010,hiraoka2016}, a tool that in
granular matter has been applied mostly to force networks~\cite{kramar2013,pugnaloni2016,kondic2016,basak2021,basak2023}. As disks centred
on the obstacles grow, a hole appears when they enclose it and disappears when they cover it. The radius at which it disappears is that of
the largest empty disk it contains. We use two numbers. The first, $w_1$, is the Wasserstein distance per obstacle between the persistence
diagram of the holes and that of the triangular lattice~\cite{cohenStainer2007}. The second, $\sigma_m$, is the standard deviation of the
hole radii. It is zero in the lattice, small in patterns whose holes are all alike, and large in RSA. As Fig.~\ref{fig:system}(i) shows,
$w_1$ separates the lattice from all the other arrays but varies little among the disordered ones, whereas $\sigma_m$ covers a wide range.

These measures are isotropic and take no account of the direction of gravity. A grain can rest on two obstacles if they are closer than
$2R+d$ and the grain, in contact with both, has its centre between them in $x$, with no third obstacle in the way. We call such a pair a
\emph{V trap}, and denote by $\nV$ the number of V traps per obstacle. The lattice and the stealthy pattern with $\chi=0.45$ have no V trap
for grains of unit diameter. Details of the calculation, and values for all arrays, are in the SI (Sects.~\SIarrays\ and \SIdesc).

\subsection{Observables}
\label{sec:observables}

For single grains we measure the trapped fraction $\ft$, the descent velocity $v_y$, from the slope of the mean arrival time against
depth, and the transverse dispersivity $\lx$, defined as in Ref.~\cite{bruno2003} by
\begin{equation}
  \langle\Delta x^2\rangle-\langle\Delta x\rangle^2=\sigma_0^2+\lx\,y ,
  \label{eq:lx}
\end{equation}
where both averages are taken over the grains that reach depth $y$. In dense flow we measure two quantities. The steady transmission
$\Tinf$ is the fraction that leaves among the last 40\% of the grains fed. At the highest feed rate, $\Phi=0.1$, the 2500 grains are fed in
about the time that one grain takes to cross the band (0.8 to 1.3 times the median transit time), so that $\Tinf$ then describes the last
part of a finite feed rather than an established steady flow. The pile fraction $\pp$ is the fraction of the grains trapped at
the end that touch another trapped grain.

Observables are computed for each array and then averaged over arrays. Error bars in the figures are 95\% confidence intervals over arrays,
except in Fig.~\ref{fig:dispersion}, where they are standard errors. An observable $o$ also fluctuates from one array to another of the
same type. We separate the contribution of the quenched disorder, $\sigb$, from the noise due to the finite number of grains by
\begin{equation}
  \sigb=\operatorname{var}(o)-\langle s^2\rangle ,
  \label{eq:sigmab}
\end{equation}
where $\operatorname{var}(o)$ is the variance over arrays and $s$ the sampling error within an array, estimated by resampling its
trajectories. The SI (Sect.~\SIstat) describes the sample sizes and the statistical analysis.

Claude (Anthropic), a large language model, was used to assist with code development and data analysis, and with the English writing. The author verified the code, the results and the text.

\section{Results}
\label{sec:results}

\subsection{Dispersion and trapping of single grains}
\label{sec:single}

\begin{figure*}[t]
\centering
\includegraphics[width=\textwidth]{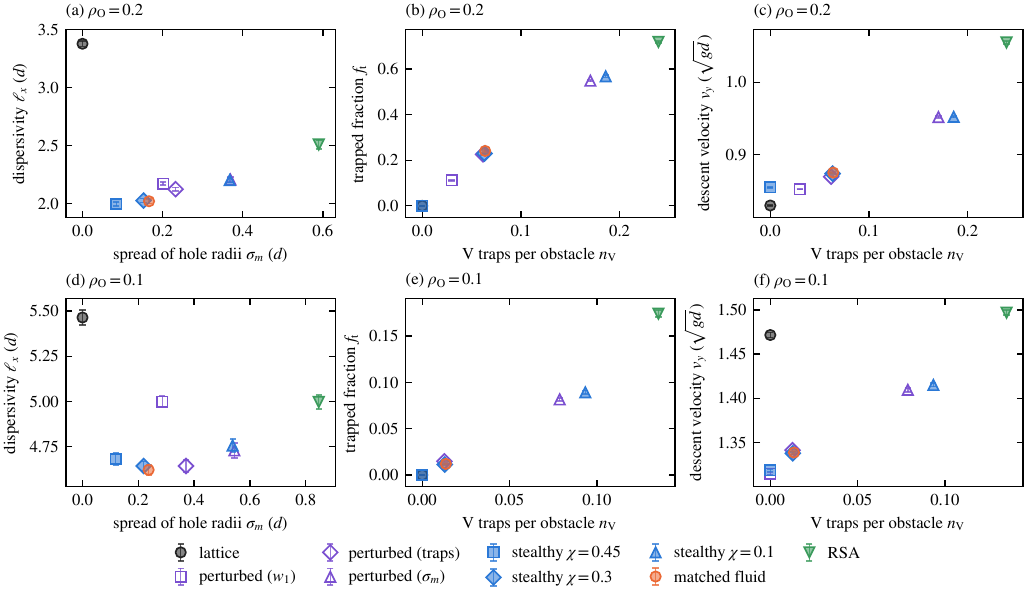}
\caption{Single grains in the nine types of array at $\rhoO=0.2$ (a--c) and $0.1$ (d--f). (a, d) Transverse dispersivity against the
spread of hole radii. (b, e) Trapped fraction and (c, f) descent velocity against the number of V traps per obstacle. Open symbols:
perturbed lattices, each labelled by the property it shares with a stealthy pattern. Bars are standard errors, in most cases smaller than
the symbols.}
\label{fig:dispersion}
\end{figure*}

The lateral dispersion of single grains does not vary monotonically with disorder [Fig.~\ref{fig:dispersion}(a,d)]. At both densities it is
largest in the triangular lattice. It drops in the patterns that have only short-range order, and takes its lowest values, equal within a
few percent, in the stealthy patterns with $\chi\ge0.3$ and the matched fluid. At $\rhoO=0.2$ the dispersivity then grows with the
spread of hole sizes and reaches its highest value among the disordered arrays in RSA, where wide holes let a grain travel far between
collisions. At $\rhoO=0.1$ the disordered arrays differ by less than 10\%, without a clear trend in $\sigma_m$. The perturbed lattice with
the smallest displacements departs from the other disordered arrays towards the lattice value at both densities, which suggests that it
keeps some memory of the rows.

Trapping follows a different property. The trapped fraction grows almost linearly with the number of V traps, and at each density the nine
types of array fall close to a single curve [Fig.~\ref{fig:dispersion}(b,e)]. Hyperuniform arrays, the fluid and RSA, for which $S(0)$ is
close to one, all follow it. Plotted against $w_1$ or $\sigma_m$, the same data scatter (SI, Sect.~\SIsingle). A grain is trapped where
it finds two close obstacles \emph{below} it, a condition that an isotropic measure does not capture. The descent velocity also increases
with $\nV$ [Fig.~\ref{fig:dispersion}(c,f)]. Traps remove the slow grains, so that the grains that get through a trap-rich array are, on
average, the faster ones. The lattice at $\rhoO=0.1$ is an exception, because it has no traps and grains fall fast along its open vertical
lanes.

The role of local structure can be tested on pairs of arrays that share one property. The perturbed lattice and the stealthy pattern with
the same $\sigma_m$ have a similar number of traps, and their dispersivity and descent velocity agree within 1\%, although one derives from
a crystal and the other from a disordered ground state. The two arrays with the same $w_1$ are also hyperuniform, yet at $\rhoO=0.2$ one
traps a tenth of the grains and the other none. The stealthy pattern and its fluid are hardly distinguishable in
Fig.~\ref{fig:dispersion}. Their dispersivities agree within 1\%, and the fluid traps a few percent more grains. About a third of this small
excess is due to the slightly larger number of traps in the fluid. The rest comes from a somewhat higher probability of capture in each
trap, whose origin we have not identified (SI, Sect.~\SItrap).

\subsection{Fluctuations between arrays}
\label{sec:widths}

\begin{figure*}[t]
\centering
\includegraphics[width=\textwidth]{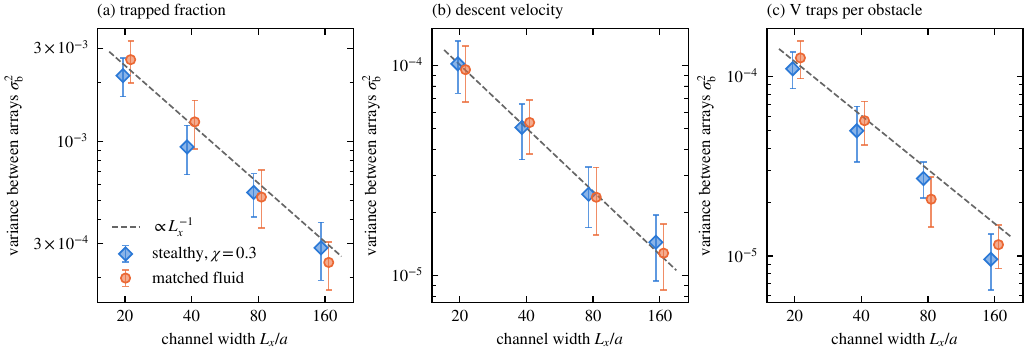}
\caption{Variance between arrays, $\sigb$, against the width of the channel for the stealthy pattern ($\chi=0.3$) and the matched fluid at
$\rhoO=0.2$: (a) trapped fraction, (b) descent velocity and (c) number of V traps per obstacle. Each point is computed from 100 arrays.
Dashed lines have slope $-1$. Symbols are shifted horizontally for clarity.}
\label{fig:widths}
\end{figure*}

Hyperuniform patterns are defined by the way their fluctuations decrease with size, so their effect on the flow should be sought in the
variation from one array to another. If the flow inherited the suppression of density fluctuations, the variance of an observable would
decrease faster with the width of the channel in stealthy arrays than in the fluid. This does not happen [Fig.~\ref{fig:widths}(a,b)].
Over a factor of eight in width, the variances of the trapped fraction and of the descent velocity decrease as $L_x^{-1}$ in both cases, as
expected if a wide channel behaves as a set of independent narrow ones. The values for the stealthy pattern and for the fluid coincide
within their uncertainty. The other observables behave in the same way whenever the quenched disorder can be resolved from the sampling
noise (SI, Sect.~\SIwidth).

This behaviour follows from that of the V traps, which control trapping. Their number fluctuates between arrays like a quantity made of
independent contributions, also in the stealthy pattern [Fig.~\ref{fig:widths}(c)]. Stealthiness constrains the Fourier components of the
density of points. The number of pairs with a given separation and orientation remains unconstrained, because it depends on how two or
three neighbours are placed with respect to each other. The grains respond to that local motif and therefore to its ordinary fluctuations.

\subsection{Memory of the trajectory and mixing}
\label{sec:memory}

\begin{figure*}[t]
\centering
\includegraphics[width=\textwidth]{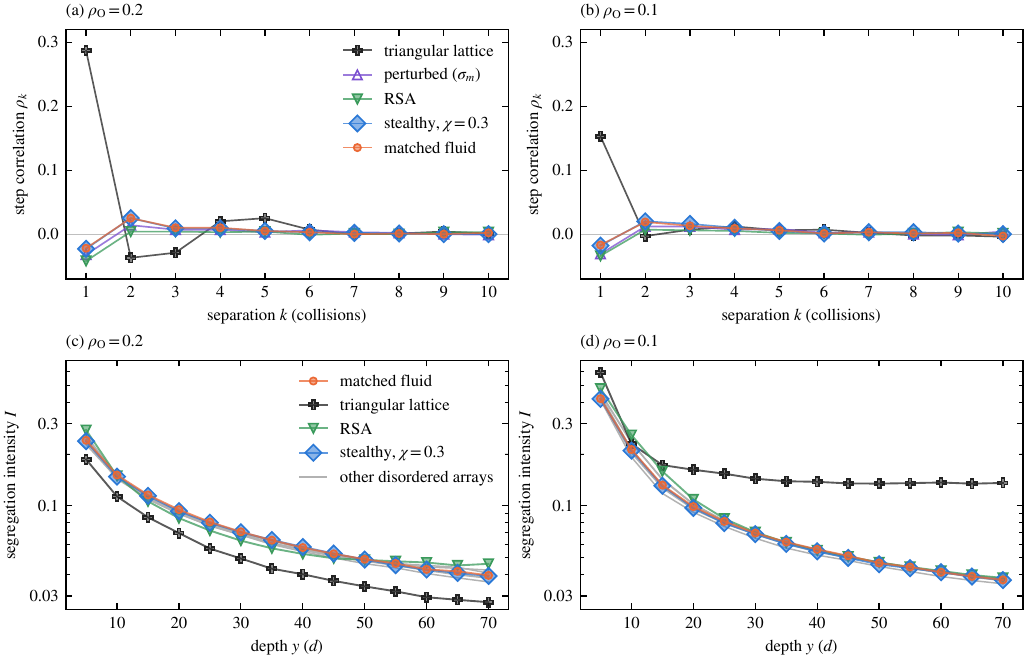}
\caption{(a, b) Correlation between lateral steps $k$ collisions apart, where a step is the lateral displacement between successive
collisions with obstacles. (c, d) Intensity of segregation of two streams of identical grains released from points $2a$ apart, against
depth. Left, $\rhoO=0.2$; right, $\rhoO=0.1$. Statistical errors in (a, b) are smaller than the symbols.}
\label{fig:memory}
\end{figure*}

The dispersion of a grain depends on the length of its lateral steps and on the correlation between them.
Figure~\ref{fig:memory}(a,b) shows the correlation $\rho_k$ between steps separated by $k$ collisions. In all the disordered arrays it is
a few hundredths at most and disappears after a few collisions, so the trajectory is close to a random walk with independent steps. The
stealthy pattern and the fluid give the same curve. In the lattice consecutive steps are positively correlated, because a grain that moves
to one side tends to continue along the open directions of the array. This persistence raises the lateral variance about 50\% above that of
independent steps at $\rhoO=0.2$ and 35\% at $\rhoO=0.1$, against 5--7\% in the stealthy pattern and the fluid (SI, Sect.~\SIsteps). It
explains the high dispersivity of the lattice in Fig.~\ref{fig:dispersion}(a,d). Correlated steps of this kind were needed to describe
dispersion in ordered pillar arrays~\cite{smirnov2015}. They disappear with long-range order, whether the disordered pattern is
hyperuniform or not.

To study mixing we consider two streams of identical grains released a distance $2a$ apart, and measure at each depth the intensity of
segregation $I$~\cite{danckwerts1952}, which is one when the streams are separate and zero when they are fully mixed
[Fig.~\ref{fig:memory}(c,d)]. All the disordered arrays give nearly the same $I(y)$. The lattice departs from them in opposite directions at
the two densities. In the denser one it mixes faster than any disordered array, as its larger dispersion suggests. In the more open one the
segregation stops decreasing after some $30d$, even though the dispersivity is again the largest, because about a fifth of the grains fall
straight through the vertical lanes and never meet the other stream. A regular array may therefore be a good or a poor mixer depending on
its density. Disorder of any type removes the lanes and makes mixing predictable. Grain size changes the width of the exit distribution but
not its centre, so none of these arrays sorts grains by position, unlike an array with shifted rows (SI, Sect.~\SIsize).

\subsection{Dense flow: filling of traps and jamming}
\label{sec:dense}

\begin{figure*}[t]
\centering
\includegraphics[width=\textwidth]{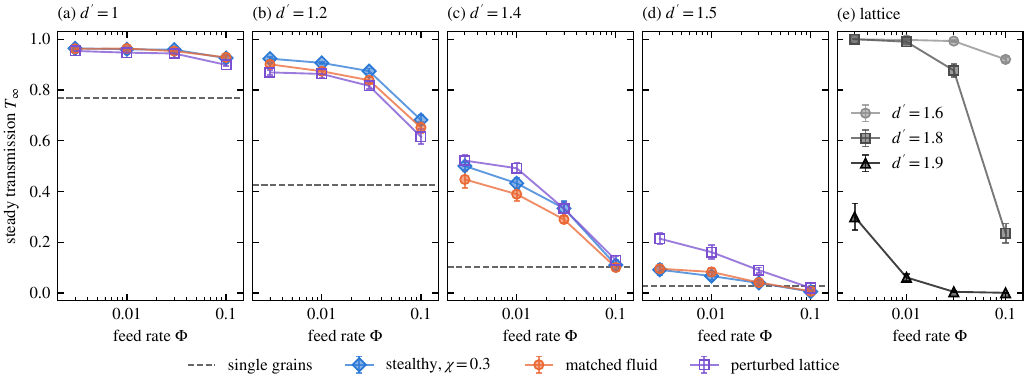}
\caption{Steady transmission in dense flow against the feed rate at $\rhoO=0.2$. (a--d) Disordered arrays for four grain diameters $d'$;
the dashed line is the fraction of single grains that cross the same arrays (average of the three types, which differ by less than
0.01). The perturbed lattice is the one matched to the number of V traps of the stealthy pattern. (e) Triangular lattice, for grains close to
the free gap between its obstacles, $2.0d$.}
\label{fig:transmission}
\end{figure*}

In dense flow the grains that stop modify the array. Figure~\ref{fig:transmission}(a--d) shows the steady transmission of three disordered
arrays with practically the same number of traps as a function of the feed rate. At low feed rate the transmission is much higher than for
single grains, and for $d'=1.2$ it is twice as high. A trapped grain occupies its trap, and those that come later pass over it. The first
grains thus deactivate part of the array for the rest. As the feed rate increases the transmission decreases, because grains now arrive
together at narrow passages and block each other. At the highest feed rate
it returns close to the single-grain value for $d'=1.4$ and falls below it for $d'=1.5$.

The triangular lattice has no V traps and displays only the second process [Fig.~\ref{fig:transmission}(e)]. At low feed rate it transmits
practically every grain up to $d'\simeq1.8$. It jams abruptly when the grain diameter approaches the free gap between obstacles, at smaller
sizes the higher the feed rate. This is the collective clogging known from periodic obstacle arrays~\cite{nguyen2017}. The disordered
arrays show no such threshold. They always contain pairs of obstacles close enough to hold a grain, and their transmission decreases
gradually with $d'$.

\begin{figure*}[t]
\centering
\includegraphics[width=\textwidth]{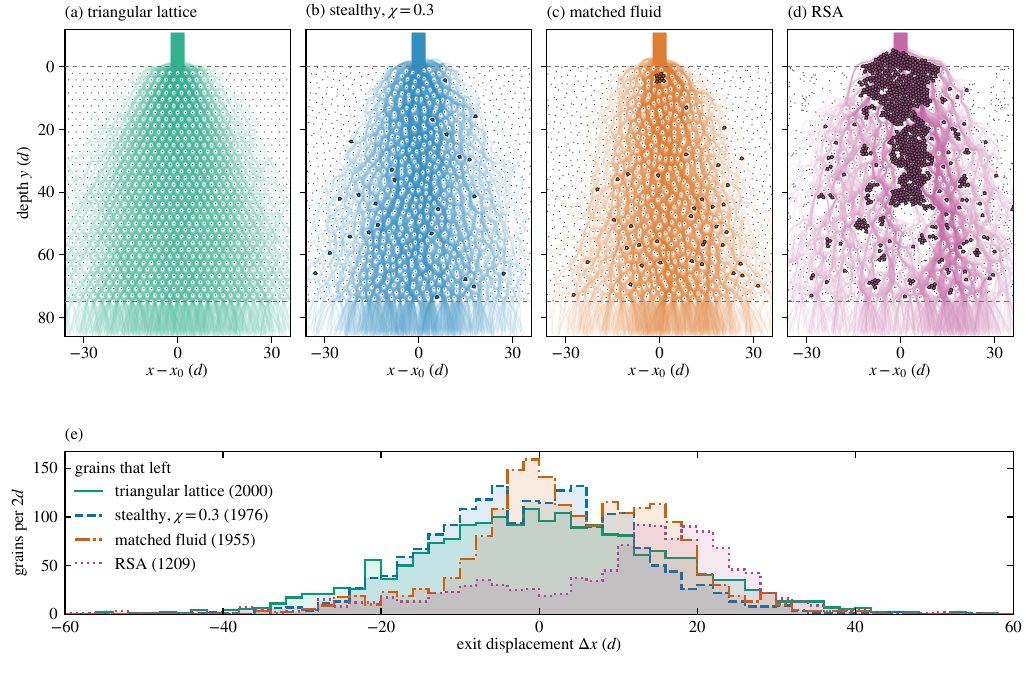}
\caption{Final state of dense runs with grains of unit diameter fed from a central source, for (from left to right) the triangular lattice,
a stealthy array, the matched fluid and RSA at $\rhoO=0.2$. (a--d) Shaded traces: accumulated density of trajectories. Dark disks: grains at
rest. (e) Distribution of the exit displacement $\Delta x$; in brackets, the number of grains that left. One run of 2000 grains for each array, at $\Phi=3.1\times10^{-3}$, which illustrates the flow and is not a statistical comparison; the
complete runs are shown in Online Resource~2.}
\label{fig:frame}
\end{figure*}

Figure~\ref{fig:frame} illustrates these differences for grains of unit diameter fed from a central source. The lattice holds no grain and
spreads the plume most. In RSA many grains stop, and the piles they form under the source divert the flow. The stealthy array and the fluid
look alike, with a few isolated trapped grains and plumes of the same shape. The exit distributions over sets of arrays confirm this
similarity, since their widths differ by less than about 5\% at three feed rates (SI, Sect.~\SIexit). At this grain size, collisions
between grains do not make the hyperuniform array any different from its fluid.

\subsection{Piles of trapped grains}
\label{sec:piles}

\begin{figure*}[t]
\centering
\includegraphics[width=0.72\textwidth]{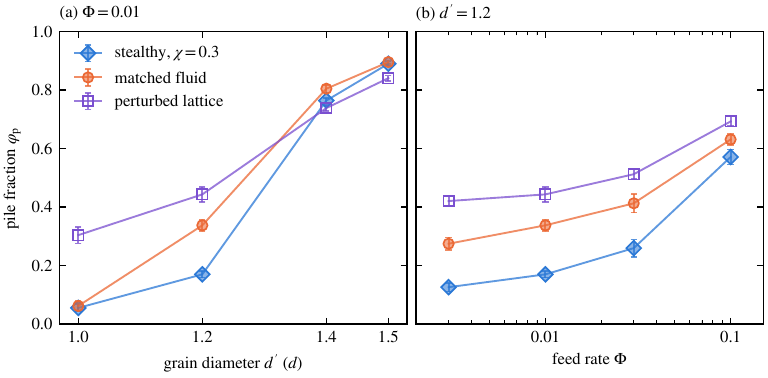}
\caption{Pile fraction, the fraction of trapped grains in contact with another trapped grain, (a) against the grain diameter at $\Phi=0.01$
and (b) against the feed rate for $d'=1.2$. Same runs as in Fig.~\ref{fig:transmission}.}
\label{fig:piles}
\end{figure*}

For larger grains the arrays differ in how the trapped grains are arranged. Some grains sit alone in a trap, and others gather into piles,
which obstruct the flow. Figure~\ref{fig:piles}(a) shows the pile fraction as a function of grain size. For $d'=1$, piles are rare in the
stealthy pattern and in the fluid, and for $d'\ge1.4$ most trapped grains belong to a pile in every array. At the intermediate size
$d'=1.2$ the arrays separate clearly, and the pile fraction of the stealthy pattern is about half that of the fluid. The difference is
present at all feed rates [Fig.~\ref{fig:piles}(b)], although piles become more frequent in every array as the feed rate increases. Online
Resource~1 shows the flow through one array of each kind in these conditions.

Arrays that form more piles tend to transmit less. At $\Phi=0.01$ the perturbed lattice
has the largest pile fraction and the lowest average transmission for $d'\le1.2$, and the smallest pile fraction and the highest transmission for $d'\ge1.4$,
although at $d'=1.2$ its transmission is not resolved from that of the fluid. The stealthy pattern piles less than the fluid and transmits more at $d'=1.2$ and 1.4.
At $d'=1.0$ and 1.5 our data do not distinguish these two arrays, either in pile fraction or in transmission (SI, Sect.~\SIdense). Where they differ, the effect on the
transmission is modest. At $d'=1.2$ the stealthy pattern lets through only a few percent
more grains than the fluid.

The third array in Fig.~\ref{fig:piles}, the perturbed lattice, is also hyperuniform, and its number of V traps is within 10\% of that of
the stealthy pattern. For $d'\le1.2$ it piles more than either of the other two. The two hyperuniform arrays therefore lie on opposite sides
of the fluid, which is not hyperuniform. Neither the number of traps nor the suppression of long-wavelength fluctuations determines the
piling.

\subsection{Which structure controls the piles}
\label{sec:origin}

\begin{figure*}[t]
\centering
\includegraphics[width=\textwidth]{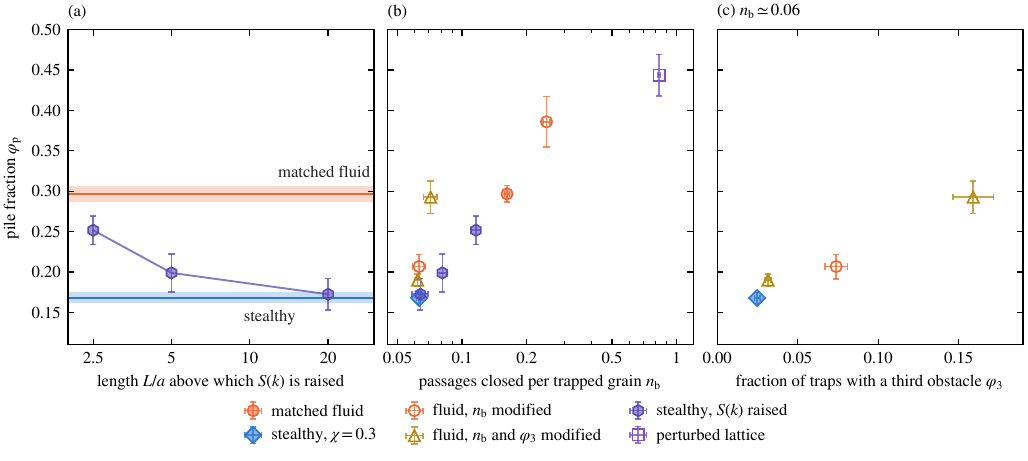}
\caption{Pile fraction for $d'=1.2$, $\rhoO=0.2$ and $\Phi=0.01$ in modified arrays. (a) Stealthy arrays in which $S(k)$ is raised to the
value of the fluid for wavelengths longer than $L$. Horizontal bands: unmodified stealthy pattern and matched fluid. (b) Against the mean
number $\nb$ of passages between obstacles that a trapped grain closes. (c) Against the fraction $\pt$ of traps with a third obstacle
next to one of the two that support the grain, for arrays with nearly the same $\nb$. The symbols in (c) are those of (b).}
\label{fig:origin}
\end{figure*}

To find the relevant length scale we took the stealthy arrays and restored their density fluctuations. The obstacles were displaced with a
smooth random field that raises $S(k)$ to the level of the fluid for all wavelengths longer than a length $L$, and leaves the arrangement of
neighbours almost intact. For $L=20a$, which removes hyperuniformity in the strict sense, the pile fraction does not change
[Fig.~\ref{fig:origin}(a)]. For $L=5a$ the change is small and remains far from closing the gap with the fluid. The array approaches the
fluid only when the fluctuations are restored down to $2.5a$, a scale at which neighbour distances are themselves altered. The low piling of
the stealthy pattern thus originates at distances of a few obstacles.

We therefore examined what happens around a trap once a grain sits in it. The grain narrows the neighbouring passages, and if one of them
becomes too narrow for the next grain, that grain may stop there and start a pile. We count the passages that a grain at rest in a V trap
closes, and call $\nb$ their mean number per trap, which is a geometrical property of the empty array. We then generated fluids with the pair
potential of the matched fluid plus an additional energy that favours or penalises such passages, keeping the number of traps, $g(r)$ and
$S(k)$ practically unchanged (SI, Sect.~\SIfluid). The pile fraction responds directly [Fig.~\ref{fig:origin}(b)]. It falls when $\nb$ is
lowered to the value of the stealthy pattern and rises when $\nb$ is increased. The stealthy arrays with restored fluctuations follow the
same trend, since at $L=2.5a$ the random displacements also increase $\nb$. In the perturbed lattice a trapped grain closes many more
passages than in any other array, which accounts for its large pile fraction. The growth weakens at large $\nb$, as it must for a fraction
that cannot exceed one.

At the lowest $\nb$ the points in Fig.~\ref{fig:origin}(b) still spread vertically, which indicates that $\nb$ is not the only relevant
feature. In the fluid, the two obstacles that support a grain are more often accompanied by a third one, too close to one of them for a
grain to pass between. The trapped grain then plugs a wider section of the array. Figure~\ref{fig:origin}(c) shows the pile fraction as a function of
the fraction $\pt$ of traps with such a third obstacle, for arrays with nearly equal $\nb$. It grows with $\pt$, and when $\pt$ is large
enough the modified fluid piles as much as the original one in spite of its low $\nb$. Keeping the traps apart from one another has a minor
effect (SI, Sect.~\SIdense).

A fluid with both $\nb$ and $\pt$ close to those of the stealthy pattern recovers about four fifths of the difference in pile fraction. The
remainder is small but resolved by our data, and we have not been able to assign it. It may be related to the 2--3\% mismatch in $g(r)$ or to
correlations among more than two obstacles. Long-wavelength fluctuations cannot be the cause, because the piles are insensitive to them
[Fig.~\ref{fig:origin}(a)].

\section{Discussion}
\label{sec:discussion}

The spatial order of the obstacles acts on the grains at two levels. Long-range order matters through the open directions of the lattice,
which correlate successive steps, widen the plume and, if the array is open enough, let part of the grains fall without mixing. Disordered
arrays lack these directions, and their dynamics depends on local configurations. Dispersion is set by the size of the holes, trapping by the
close pairs that form V traps, and piling in dense flow by the immediate surroundings of the traps. Hyperuniformity is a property of the
density at large scales. We found no effect of it on any of these observables beyond that of the local order that accompanies it.

Effective properties of a medium, such as its conductivity, are averages over the whole sample and may depend on its long-wavelength
structure~\cite{torquato2016,zhang2016}. A dissipative grain, in contrast, loses the memory of its lateral motion in a few collisions and
samples the array a few spacings at a time. Its capture in a trap and the closing of a passage by a grain at rest are local events. Constraining the number of obstacles in large windows does not constrain the number of these events, and the
fluctuations of the trap density are as large in the stealthy pattern as in the fluid.

The advantages reported for hyperuniform arrays with respect to random ones~\cite{lethien2017,su2019} should be interpreted with caution for
the same reason. A stealthy pattern is also an unusually even packing of points without lattice directions, with few close pairs, few large
holes and few obstacles grouped in threes. Any of these features may modify the motion of particles, and all of them can exist without
hyperuniformity. To tell the two contributions apart, the comparison must include a pattern with the same local structure that is not
hyperuniform. For driven particles with less dissipation or longer memory than our grains the answer could be different.

In practice, two quantities can be adjusted in an obstacle array. The number of V traps sets how many grains are held at low flow rate. The
number of passages that a trapped grain closes, alone or together with a third obstacle, sets the formation of piles. Both can be tuned with a
simple Monte Carlo procedure, as we did here, without changing the density of obstacles. This control is most useful for grains of
intermediate size, since smaller grains are seldom trapped in dense flow and larger ones pile up in any array. Stealthy patterns provide a
favourable combination of these features, but other patterns can provide it too.

The model is two-dimensional and disperses grains more than the available experiments, so its absolute values are not predictions for a real
board. The comparison between arrays is more robust. With four other combinations of $e$ and $\mu$, the pile fraction of the stealthy pattern
remains below that of the fluid. The difference is similar at low feed rate, and at $\Phi=0.03$ it is smaller for $\mu=0.6$. The small excess of trapping of single grains in the fluid also keeps its sign, although
it depends on the restitution (SI, Sect.~\SIcoef). The analysis of the piles was done for one obstacle density, one height of the band and
grains of equal size. In addition, density fluctuations in the fluid are weak, since its $S(0)$ is much smaller than that of a Poisson
pattern. Our tests on the piles therefore compare strict hyperuniformity with a small but finite compressibility. For trapping the range is
wider, because RSA follows the same curve as the rest of the arrays.

\section{Conclusions}
\label{sec:conclusions}

We have studied how grains fall through two-dimensional arrays of obstacles that differ in their spatial order and have the same density.
Single grains disperse most in the triangular lattice, because successive steps are correlated, and least in arrays with only short-range
order. The fraction of them that is trapped grows almost linearly with the number of V-shaped pairs of obstacles. A stealthy hyperuniform
pattern and a fluid with the same pair correlation give the same dispersion, memory and mixing, almost the same trapping, and the same
decrease of fluctuations with the size of the system. In dense flow, trapped grains fill the traps and enhance the transmission until jamming
sets in. For grains of intermediate size the stealthy pattern then develops fewer piles than the fluid. This difference survives the loss of
hyperuniformity. Most of it is explained by the passages that a trapped grain closes and by the obstacles that accompany the traps. Controlling a
granular flow through obstacles therefore requires the design of this local geometry rather than the suppression of density fluctuations at
large scales. Simulations in three dimensions and with polydisperse grains, and experiments with fabricated arrays, would show how far
this conclusion holds.

\section*{Supplementary information}
The Supplementary Information (Online Resource~3, PDF) describes the validation of the contact model, the numerical methods, the generation of the arrays, the
descriptors and the statistical analysis, and contains the tables and additional figures for all the results.

\textbf{Online Resource 1} (MP4, 38~s). Dense flow of grains with $d'=1.2$ at $\rhoO=0.2$ and $\Phi=0.01$ through one stealthy array
($\chi=0.3$, top) and one array of the matched fluid (bottom), over the full width of the channel, one frame per unit of time. For each type we
show the array whose final pile fraction is closest to the mean. Grains are drawn light while they move, in an intermediate tone once at
rest, and dark when at rest in contact with another grain at rest.

\textbf{Online Resource 2} (MP4, 74~s). Dense flow of grains of unit diameter fed from a central source of width $4d$ at
$\Phi=3.1\times10^{-3}$ through the triangular lattice, a stealthy array ($\chi=0.3$), the matched fluid and RSA at $\rhoO=0.2$, one frame
per unit of time. Each panel is a window of width $72d$ centred on the source. Trajectories accumulate as coloured traces, and grains at
rest are drawn as dark disks. The histograms show the exit displacement of the grains that have left. Figure~\ref{fig:frame} shows its final state.

\section*{Acknowledgements}
The author thanks Enrique Lomba and Ariel Meyra for discussions that inspired this work.

\section*{Statements and Declarations}

\textbf{Funding.} This work was supported by Universidad Tecnol\'ogica Nacional through project PID MATCLP10087C.

\textbf{Competing interests.} The author declares no competing interests.

\textbf{Data availability.} The obstacle arrays are available in Zenodo~\cite{carlevaro2026arrays}
(\url{https://doi.org/10.5281/zenodo.25671139}). The tables from which the figures are drawn are in the same repository as the code. The
trajectories are not stored because of their size, but they can be generated again with the programs, parameters and random seeds provided
there.

\textbf{Code availability.} The simulator, the generators of the arrays, the definition of all the simulations and the analysis and
figure scripts are available at \url{https://github.com/manuxch/galton-hyperuniform}, version 1.1.0, archived in Zenodo~\cite{carlevaro2027code}
(\url{https://doi.org/10.5281/zenodo.25953722}).
The stealthy patterns were generated with hyperuniform2D~\cite{hyperuniform2d2026}, and
trap depths and persistence diagrams of fields were computed with persistence2D~\cite{carlevaro2026p2d}; both are openly available.

\textbf{Use of artificial intelligence.} Claude (Anthropic), a large language model, was used to assist with code development and data analysis, and with the English writing. The author verified the code, the results and the text, and takes full responsibility for the content of the article.

\textbf{Author contribution.} C.M.C. designed the study, wrote the code, ran the simulations, analysed the data and wrote the
manuscript.

\bibliography{refs}

\begin{thebibliography}{39}%
\makeatletter
\providecommand \@ifxundefined [1]{%
 \@ifx{#1\undefined}
}%
\providecommand \@ifnum [1]{%
 \ifnum #1\expandafter \@firstoftwo
 \else \expandafter \@secondoftwo
 \fi
}%
\providecommand \@ifx [1]{%
 \ifx #1\expandafter \@firstoftwo
 \else \expandafter \@secondoftwo
 \fi
}%
\providecommand \natexlab [1]{#1}%
\providecommand \enquote  [1]{``#1''}%
\providecommand \bibnamefont  [1]{#1}%
\providecommand \bibfnamefont [1]{#1}%
\providecommand \citenamefont [1]{#1}%
\providecommand \href@noop [0]{\@secondoftwo}%
\providecommand \href [0]{\begingroup \@sanitize@url \@href}%
\providecommand \@href[1]{\@@startlink{#1}\@@href}%
\providecommand \@@href[1]{\endgroup#1\@@endlink}%
\providecommand \@sanitize@url [0]{\catcode `\\12\catcode `\$12\catcode
  `\&12\catcode `\#12\catcode `\^12\catcode `\_12\catcode `\%12\relax}%
\providecommand \@@startlink[1]{}%
\providecommand \@@endlink[0]{}%
\providecommand \url  [0]{\begingroup\@sanitize@url \@url }%
\providecommand \@url [1]{\endgroup\@href {#1}{\urlprefix }}%
\providecommand \urlprefix  [0]{URL }%
\providecommand \Eprint [0]{\href }%
\providecommand \doibase [0]{https://doi.org/}%
\providecommand \selectlanguage [0]{\@gobble}%
\providecommand \bibinfo  [0]{\@secondoftwo}%
\providecommand \bibfield  [0]{\@secondoftwo}%
\providecommand \translation [1]{[#1]}%
\providecommand \BibitemOpen [0]{}%
\providecommand \bibitemStop [0]{}%
\providecommand \bibitemNoStop [0]{.\EOS\space}%
\providecommand \EOS [0]{\spacefactor3000\relax}%
\providecommand \BibitemShut  [1]{\csname bibitem#1\endcsname}%
\let\auto@bib@innerbib\@empty
\bibitem [{\citenamefont {Bruno}\ \emph {et~al.}(2001)\citenamefont {Bruno},
  \citenamefont {Ippolito},\ and\ \citenamefont {Calvo}}]{bruno2001}%
  \BibitemOpen
  \bibfield  {author} {\bibinfo {author} {\bibfnamefont {L.}~\bibnamefont
  {Bruno}}, \bibinfo {author} {\bibfnamefont {I.}~\bibnamefont {Ippolito}},\
  and\ \bibinfo {author} {\bibfnamefont {A.}~\bibnamefont {Calvo}},\ }\bibfield
   {title} {\bibinfo {title} {Granular mixing in a {Galton} board},\ }\href
  {https://doi.org/10.1007/pl00010891} {\bibfield  {journal} {\bibinfo
  {journal} {Granul. Matter}\ }\textbf {\bibinfo {volume} {3}},\ \bibinfo
  {pages} {83{\textendash}86} (\bibinfo {year} {2001})}\BibitemShut {NoStop}%
\bibitem [{\citenamefont {Bruno}\ \emph {et~al.}(2003)\citenamefont {Bruno},
  \citenamefont {Calvo},\ and\ \citenamefont {Ippolito}}]{bruno2003}%
  \BibitemOpen
  \bibfield  {author} {\bibinfo {author} {\bibfnamefont {L.}~\bibnamefont
  {Bruno}}, \bibinfo {author} {\bibfnamefont {A.}~\bibnamefont {Calvo}},\ and\
  \bibinfo {author} {\bibfnamefont {I.}~\bibnamefont {Ippolito}},\ }\bibfield
  {title} {\bibinfo {title} {Dispersive flow of disks through a two-dimensional
  {Galton} board},\ }\href {https://doi.org/10.1140/epje/i2002-10152-7}
  {\bibfield  {journal} {\bibinfo  {journal} {Eur. Phys. J. E}\ }\textbf
  {\bibinfo {volume} {11}},\ \bibinfo {pages} {131{\textendash}140} (\bibinfo
  {year} {2003})}\BibitemShut {NoStop}%
\bibitem [{\citenamefont {Benito}\ \emph {et~al.}(2007)\citenamefont {Benito},
  \citenamefont {Meglio}, \citenamefont {Ippolito}, \citenamefont {Re},\ and\
  \citenamefont {Vidales}}]{benito2007}%
  \BibitemOpen
  \bibfield  {author} {\bibinfo {author} {\bibfnamefont {J.~G.}\ \bibnamefont
  {Benito}}, \bibinfo {author} {\bibfnamefont {G.}~\bibnamefont {Meglio}},
  \bibinfo {author} {\bibfnamefont {I.}~\bibnamefont {Ippolito}}, \bibinfo
  {author} {\bibfnamefont {M.}~\bibnamefont {Re}},\ and\ \bibinfo {author}
  {\bibfnamefont {A.~M.}\ \bibnamefont {Vidales}},\ }\bibfield  {title}
  {\bibinfo {title} {Exit distribution function crossover in a {Galton}
  board},\ }\href {https://doi.org/10.1007/s10035-007-0036-4} {\bibfield
  {journal} {\bibinfo  {journal} {Granul. Matter}\ }\textbf {\bibinfo {volume}
  {9}},\ \bibinfo {pages} {159{\textendash}168} (\bibinfo {year}
  {2007})}\BibitemShut {NoStop}%
\bibitem [{\citenamefont {Benito}\ \emph {et~al.}(2008)\citenamefont {Benito},
  \citenamefont {Ippolito},\ and\ \citenamefont {Vidales}}]{benito2008}%
  \BibitemOpen
  \bibfield  {author} {\bibinfo {author} {\bibfnamefont {J.}~\bibnamefont
  {Benito}}, \bibinfo {author} {\bibfnamefont {I.}~\bibnamefont {Ippolito}},\
  and\ \bibinfo {author} {\bibfnamefont {A.}~\bibnamefont {Vidales}},\
  }\bibfield  {title} {\bibinfo {title} {Improving mixture of grains by using
  bi-dimensional {Galton} boards},\ }\href
  {https://doi.org/10.1016/j.physa.2008.05.003} {\bibfield  {journal} {\bibinfo
   {journal} {Physica A}\ }\textbf {\bibinfo {volume} {387}},\ \bibinfo {pages}
  {5371{\textendash}5380} (\bibinfo {year} {2008})}\BibitemShut {NoStop}%
\bibitem [{\citenamefont {Benito}\ \emph {et~al.}(2009)\citenamefont {Benito},
  \citenamefont {Vidales},\ and\ \citenamefont {Ippolito}}]{benito2009}%
  \BibitemOpen
  \bibfield  {author} {\bibinfo {author} {\bibfnamefont {J.~G.}\ \bibnamefont
  {Benito}}, \bibinfo {author} {\bibfnamefont {A.~M.}\ \bibnamefont
  {Vidales}},\ and\ \bibinfo {author} {\bibfnamefont {I.}~\bibnamefont
  {Ippolito}},\ }\bibfield  {title} {\bibinfo {title} {Segregation in a
  {Galton} board},\ }\href {https://doi.org/10.1088/1742-6596/166/1/012003}
  {\bibfield  {journal} {\bibinfo  {journal} {J. Phys.: Conf. Ser.}\ }\textbf
  {\bibinfo {volume} {166}},\ \bibinfo {pages} {{012003}} (\bibinfo {year}
  {2009})}\BibitemShut {NoStop}%
\bibitem [{\citenamefont {Keppler}\ \emph {et~al.}(2026)\citenamefont
  {Keppler}, \citenamefont {B{\'e}rcesi},\ and\ \citenamefont
  {T{\'o}th}}]{keppler2026}%
  \BibitemOpen
  \bibfield  {author} {\bibinfo {author} {\bibfnamefont {I.}~\bibnamefont
  {Keppler}}, \bibinfo {author} {\bibfnamefont {G.}~\bibnamefont
  {B{\'e}rcesi}},\ and\ \bibinfo {author} {\bibfnamefont {J.}~\bibnamefont
  {T{\'o}th}},\ }\bibfield  {title} {\bibinfo {title} {{Galton} board as
  colliding static mixer},\ }\href {https://doi.org/10.1061/jenmdt.emeng-8256}
  {\bibfield  {journal} {\bibinfo  {journal} {J. Eng. Mech.}\ }\textbf
  {\bibinfo {volume} {152}},\ \bibinfo {pages} {{04026003}} (\bibinfo {year}
  {2026})}\BibitemShut {NoStop}%
\bibitem [{\citenamefont {Chernov}\ and\ \citenamefont
  {Dolgopyat}(2008)}]{chernov2008}%
  \BibitemOpen
  \bibfield  {author} {\bibinfo {author} {\bibfnamefont {N.}~\bibnamefont
  {Chernov}}\ and\ \bibinfo {author} {\bibfnamefont {D.}~\bibnamefont
  {Dolgopyat}},\ }\bibfield  {title} {\bibinfo {title} {The {Galton} board:
  Limit theorems and recurrence},\ }\href
  {https://doi.org/10.1090/s0894-0347-08-00626-7} {\bibfield  {journal}
  {\bibinfo  {journal} {J. Am. Math. Soc.}\ }\textbf {\bibinfo {volume} {22}},\
  \bibinfo {pages} {821{\textendash}858} (\bibinfo {year} {2008})}\BibitemShut
  {NoStop}%
\bibitem [{\citenamefont {Huang}\ \emph {et~al.}(2004)\citenamefont {Huang},
  \citenamefont {Cox}, \citenamefont {Austin},\ and\ \citenamefont
  {Sturm}}]{huang2004}%
  \BibitemOpen
  \bibfield  {author} {\bibinfo {author} {\bibfnamefont {L.~R.}\ \bibnamefont
  {Huang}}, \bibinfo {author} {\bibfnamefont {E.~C.}\ \bibnamefont {Cox}},
  \bibinfo {author} {\bibfnamefont {R.~H.}\ \bibnamefont {Austin}},\ and\
  \bibinfo {author} {\bibfnamefont {J.~C.}\ \bibnamefont {Sturm}},\ }\bibfield
  {title} {\bibinfo {title} {Continuous particle separation through
  deterministic lateral displacement},\ }\href
  {https://doi.org/10.1126/science.1094567} {\bibfield  {journal} {\bibinfo
  {journal} {Science}\ }\textbf {\bibinfo {volume} {304}},\ \bibinfo {pages}
  {987{\textendash}990} (\bibinfo {year} {2004})}\BibitemShut {NoStop}%
\bibitem [{\citenamefont {Zuriguel}\ \emph {et~al.}(2014)\citenamefont
  {Zuriguel}, \citenamefont {Parisi}, \citenamefont {Hidalgo}, \citenamefont
  {Lozano}, \citenamefont {Janda}, \citenamefont {Gago}, \citenamefont
  {Peralta}, \citenamefont {Ferrer}, \citenamefont {Pugnaloni}, \citenamefont
  {Cl{\'e}ment}, \citenamefont {Maza}, \citenamefont {Pagonabarraga},\ and\
  \citenamefont {Garcimart{\'\i}n}}]{zuriguel2014}%
  \BibitemOpen
  \bibfield  {author} {\bibinfo {author} {\bibfnamefont {I.}~\bibnamefont
  {Zuriguel}}, \bibinfo {author} {\bibfnamefont {D.~R.}\ \bibnamefont
  {Parisi}}, \bibinfo {author} {\bibfnamefont {R.~C.}\ \bibnamefont {Hidalgo}},
  \bibinfo {author} {\bibfnamefont {C.}~\bibnamefont {Lozano}}, \bibinfo
  {author} {\bibfnamefont {A.}~\bibnamefont {Janda}}, \bibinfo {author}
  {\bibfnamefont {P.~A.}\ \bibnamefont {Gago}}, \bibinfo {author}
  {\bibfnamefont {J.~P.}\ \bibnamefont {Peralta}}, \bibinfo {author}
  {\bibfnamefont {L.~M.}\ \bibnamefont {Ferrer}}, \bibinfo {author}
  {\bibfnamefont {L.~A.}\ \bibnamefont {Pugnaloni}}, \bibinfo {author}
  {\bibfnamefont {E.}~\bibnamefont {Cl{\'e}ment}}, \bibinfo {author}
  {\bibfnamefont {D.}~\bibnamefont {Maza}}, \bibinfo {author} {\bibfnamefont
  {I.}~\bibnamefont {Pagonabarraga}},\ and\ \bibinfo {author} {\bibfnamefont
  {A.}~\bibnamefont {Garcimart{\'\i}n}},\ }\bibfield  {title} {\bibinfo {title}
  {Clogging transition of many-particle systems flowing through bottlenecks},\
  }\href {https://doi.org/10.1038/srep07324} {\bibfield  {journal} {\bibinfo
  {journal} {Sci. Rep.}\ }\textbf {\bibinfo {volume} {4}},\ \bibinfo {pages}
  {7324} (\bibinfo {year} {2014})}\BibitemShut {NoStop}%
\bibitem [{\citenamefont {Nguyen}\ \emph {et~al.}(2017)\citenamefont {Nguyen},
  \citenamefont {Reichhardt},\ and\ \citenamefont {Reichhardt}}]{nguyen2017}%
  \BibitemOpen
  \bibfield  {author} {\bibinfo {author} {\bibfnamefont {H.~T.}\ \bibnamefont
  {Nguyen}}, \bibinfo {author} {\bibfnamefont {C.}~\bibnamefont {Reichhardt}},\
  and\ \bibinfo {author} {\bibfnamefont {C.~J.~O.}\ \bibnamefont
  {Reichhardt}},\ }\bibfield  {title} {\bibinfo {title} {Clogging and jamming
  transitions in periodic obstacle arrays},\ }\href
  {https://doi.org/10.1103/physreve.95.030902} {\bibfield  {journal} {\bibinfo
  {journal} {Phys. Rev. E}\ }\textbf {\bibinfo {volume} {95}},\ \bibinfo
  {pages} {{030902}} (\bibinfo {year} {2017})}\BibitemShut {NoStop}%
\bibitem [{\citenamefont {P{\'e}ter}\ \emph {et~al.}(2018)\citenamefont
  {P{\'e}ter}, \citenamefont {Lib{\'a}l}, \citenamefont {Reichhardt},\ and\
  \citenamefont {Reichhardt}}]{peter2018}%
  \BibitemOpen
  \bibfield  {author} {\bibinfo {author} {\bibfnamefont {H.}~\bibnamefont
  {P{\'e}ter}}, \bibinfo {author} {\bibfnamefont {A.}~\bibnamefont
  {Lib{\'a}l}}, \bibinfo {author} {\bibfnamefont {C.}~\bibnamefont
  {Reichhardt}},\ and\ \bibinfo {author} {\bibfnamefont {C.~J.~O.}\
  \bibnamefont {Reichhardt}},\ }\bibfield  {title} {\bibinfo {title} {Crossover
  from jamming to clogging behaviours in heterogeneous environments},\ }\href
  {https://doi.org/10.1038/s41598-018-28256-6} {\bibfield  {journal} {\bibinfo
  {journal} {Sci. Rep.}\ }\textbf {\bibinfo {volume} {8}},\ \bibinfo {pages}
  {10252} (\bibinfo {year} {2018})}\BibitemShut {NoStop}%
\bibitem [{\citenamefont {Torquato}\ and\ \citenamefont
  {Stillinger}(2003)}]{torquato2003}%
  \BibitemOpen
  \bibfield  {author} {\bibinfo {author} {\bibfnamefont {S.}~\bibnamefont
  {Torquato}}\ and\ \bibinfo {author} {\bibfnamefont {F.~H.}\ \bibnamefont
  {Stillinger}},\ }\bibfield  {title} {\bibinfo {title} {Local density
  fluctuations, hyperuniformity, and order metrics},\ }\href
  {https://doi.org/10.1103/PhysRevE.68.041113} {\bibfield  {journal} {\bibinfo
  {journal} {Phys. Rev. E}\ }\textbf {\bibinfo {volume} {68}},\ \bibinfo
  {pages} {{041113}} (\bibinfo {year} {2003})}\BibitemShut {NoStop}%
\bibitem [{\citenamefont {Torquato}(2018)}]{torquato2018}%
  \BibitemOpen
  \bibfield  {author} {\bibinfo {author} {\bibfnamefont {S.}~\bibnamefont
  {Torquato}},\ }\bibfield  {title} {\bibinfo {title} {Hyperuniform states of
  matter},\ }\href {https://doi.org/10.1016/j.physrep.2018.03.001} {\bibfield
  {journal} {\bibinfo  {journal} {Phys. Rep.}\ }\textbf {\bibinfo {volume}
  {745}},\ \bibinfo {pages} {1} (\bibinfo {year} {2018})}\BibitemShut {NoStop}%
\bibitem [{\citenamefont {Torquato}\ \emph {et~al.}(2015)\citenamefont
  {Torquato}, \citenamefont {Zhang},\ and\ \citenamefont
  {Stillinger}}]{torquato2015}%
  \BibitemOpen
  \bibfield  {author} {\bibinfo {author} {\bibfnamefont {S.}~\bibnamefont
  {Torquato}}, \bibinfo {author} {\bibfnamefont {G.}~\bibnamefont {Zhang}},\
  and\ \bibinfo {author} {\bibfnamefont {F.~H.}\ \bibnamefont {Stillinger}},\
  }\bibfield  {title} {\bibinfo {title} {Ensemble theory for stealthy
  hyperuniform disordered ground states},\ }\href
  {https://doi.org/10.1103/physrevx.5.021020} {\bibfield  {journal} {\bibinfo
  {journal} {Phys. Rev. X}\ }\textbf {\bibinfo {volume} {5}},\ \bibinfo {pages}
  {{021020}} (\bibinfo {year} {2015})}\BibitemShut {NoStop}%
\bibitem [{\citenamefont {Torquato}(2016)}]{torquato2016}%
  \BibitemOpen
  \bibfield  {author} {\bibinfo {author} {\bibfnamefont {S.}~\bibnamefont
  {Torquato}},\ }\bibfield  {title} {\bibinfo {title} {Disordered hyperuniform
  heterogeneous materials},\ }\href
  {https://doi.org/10.1088/0953-8984/28/41/414012} {\bibfield  {journal}
  {\bibinfo  {journal} {J. Phys.: Condens. Matter}\ }\textbf {\bibinfo {volume}
  {28}},\ \bibinfo {pages} {414012} (\bibinfo {year} {2016})}\BibitemShut
  {NoStop}%
\bibitem [{\citenamefont {Zhang}\ \emph {et~al.}(2016)\citenamefont {Zhang},
  \citenamefont {Stillinger},\ and\ \citenamefont {Torquato}}]{zhang2016}%
  \BibitemOpen
  \bibfield  {author} {\bibinfo {author} {\bibfnamefont {G.}~\bibnamefont
  {Zhang}}, \bibinfo {author} {\bibfnamefont {F.~H.}\ \bibnamefont
  {Stillinger}},\ and\ \bibinfo {author} {\bibfnamefont {S.}~\bibnamefont
  {Torquato}},\ }\bibfield  {title} {\bibinfo {title} {Transport, geometrical,
  and topological properties of stealthy disordered hyperuniform two-phase
  systems},\ }\href {https://doi.org/10.1063/1.4972862} {\bibfield  {journal}
  {\bibinfo  {journal} {J. Chem. Phys.}\ }\textbf {\bibinfo {volume} {145}},\
  \bibinfo {pages} {244109} (\bibinfo {year} {2016})}\BibitemShut {NoStop}%
\bibitem [{\citenamefont {Ding}\ \emph {et~al.}(2018)\citenamefont {Ding},
  \citenamefont {Zheng}, \citenamefont {Xu}, \citenamefont {Jiao},\ and\
  \citenamefont {Li}}]{ding2018}%
  \BibitemOpen
  \bibfield  {author} {\bibinfo {author} {\bibfnamefont {Z.}~\bibnamefont
  {Ding}}, \bibinfo {author} {\bibfnamefont {Y.}~\bibnamefont {Zheng}},
  \bibinfo {author} {\bibfnamefont {Y.}~\bibnamefont {Xu}}, \bibinfo {author}
  {\bibfnamefont {Y.}~\bibnamefont {Jiao}},\ and\ \bibinfo {author}
  {\bibfnamefont {W.}~\bibnamefont {Li}},\ }\bibfield  {title} {\bibinfo
  {title} {Hyperuniform flow fields resulting from hyperuniform configurations
  of circular disks},\ }\href {https://doi.org/10.1103/physreve.98.063101}
  {\bibfield  {journal} {\bibinfo  {journal} {Phys. Rev. E}\ }\textbf {\bibinfo
  {volume} {98}},\ \bibinfo {pages} {{063101}} (\bibinfo {year}
  {2018})}\BibitemShut {NoStop}%
\bibitem [{\citenamefont {Aubry}\ \emph {et~al.}(2020)\citenamefont {Aubry},
  \citenamefont {Froufe-P{\'e}rez}, \citenamefont {Kuhl}, \citenamefont
  {Legrand}, \citenamefont {Scheffold},\ and\ \citenamefont
  {Mortessagne}}]{aubry2020}%
  \BibitemOpen
  \bibfield  {author} {\bibinfo {author} {\bibfnamefont {G.~J.}\ \bibnamefont
  {Aubry}}, \bibinfo {author} {\bibfnamefont {L.~S.}\ \bibnamefont
  {Froufe-P{\'e}rez}}, \bibinfo {author} {\bibfnamefont {U.}~\bibnamefont
  {Kuhl}}, \bibinfo {author} {\bibfnamefont {O.}~\bibnamefont {Legrand}},
  \bibinfo {author} {\bibfnamefont {F.}~\bibnamefont {Scheffold}},\ and\
  \bibinfo {author} {\bibfnamefont {F.}~\bibnamefont {Mortessagne}},\
  }\bibfield  {title} {\bibinfo {title} {Experimental tuning of transport
  regimes in hyperuniform disordered photonic materials},\ }\href
  {https://doi.org/10.1103/physrevlett.125.127402} {\bibfield  {journal}
  {\bibinfo  {journal} {Phys. Rev. Lett.}\ }\textbf {\bibinfo {volume} {125}},\
  \bibinfo {pages} {127402} (\bibinfo {year} {2020})}\BibitemShut {NoStop}%
\bibitem [{\citenamefont {Maher}\ \emph {et~al.}(2022)\citenamefont {Maher},
  \citenamefont {Stillinger},\ and\ \citenamefont {Torquato}}]{maher2022}%
  \BibitemOpen
  \bibfield  {author} {\bibinfo {author} {\bibfnamefont {C.~E.}\ \bibnamefont
  {Maher}}, \bibinfo {author} {\bibfnamefont {F.~H.}\ \bibnamefont
  {Stillinger}},\ and\ \bibinfo {author} {\bibfnamefont {S.}~\bibnamefont
  {Torquato}},\ }\bibfield  {title} {\bibinfo {title} {Characterization of void
  space, large-scale structure, and transport properties of maximally random
  jammed packings of superballs},\ }\href
  {https://doi.org/10.1103/physrevmaterials.6.025603} {\bibfield  {journal}
  {\bibinfo  {journal} {Phys. Rev. Mater.}\ }\textbf {\bibinfo {volume} {6}},\
  \bibinfo {pages} {{025603}} (\bibinfo {year} {2022})}\BibitemShut {NoStop}%
\bibitem [{\citenamefont {Le~Thien}\ \emph {et~al.}(2017)\citenamefont
  {Le~Thien}, \citenamefont {McDermott}, \citenamefont {Reichhardt},\ and\
  \citenamefont {Reichhardt}}]{lethien2017}%
  \BibitemOpen
  \bibfield  {author} {\bibinfo {author} {\bibfnamefont {Q.}~\bibnamefont
  {Le~Thien}}, \bibinfo {author} {\bibfnamefont {D.}~\bibnamefont {McDermott}},
  \bibinfo {author} {\bibfnamefont {C.~J.~O.}\ \bibnamefont {Reichhardt}},\
  and\ \bibinfo {author} {\bibfnamefont {C.}~\bibnamefont {Reichhardt}},\
  }\bibfield  {title} {\bibinfo {title} {Enhanced pinning for vortices in
  hyperuniform pinning arrays and emergent hyperuniform vortex configurations
  with quenched disorder},\ }\href {https://doi.org/10.1103/physrevb.96.094516}
  {\bibfield  {journal} {\bibinfo  {journal} {Phys. Rev. B}\ }\textbf {\bibinfo
  {volume} {96}},\ \bibinfo {pages} {{094516}} (\bibinfo {year}
  {2017})}\BibitemShut {NoStop}%
\bibitem [{\citenamefont {Su}\ \emph {et~al.}(2019)\citenamefont {Su},
  \citenamefont {Jiang},\ and\ \citenamefont {Hou}}]{su2019}%
  \BibitemOpen
  \bibfield  {author} {\bibinfo {author} {\bibfnamefont {J.}~\bibnamefont
  {Su}}, \bibinfo {author} {\bibfnamefont {H.}~\bibnamefont {Jiang}},\ and\
  \bibinfo {author} {\bibfnamefont {Z.}~\bibnamefont {Hou}},\ }\bibfield
  {title} {\bibinfo {title} {Disordered hyperuniform obstacles enhance sorting
  of dynamically chiral microswimmers},\ }\href
  {https://doi.org/10.1039/c9sm01090d} {\bibfield  {journal} {\bibinfo
  {journal} {Soft Matter}\ }\textbf {\bibinfo {volume} {15}},\ \bibinfo {pages}
  {6830{\textendash}6835} (\bibinfo {year} {2019})}\BibitemShut {NoStop}%
\bibitem [{\citenamefont {Zhang}\ \emph {et~al.}(2017)\citenamefont {Zhang},
  \citenamefont {Stillinger},\ and\ \citenamefont {Torquato}}]{zhang2017}%
  \BibitemOpen
  \bibfield  {author} {\bibinfo {author} {\bibfnamefont {G.}~\bibnamefont
  {Zhang}}, \bibinfo {author} {\bibfnamefont {F.~H.}\ \bibnamefont
  {Stillinger}},\ and\ \bibinfo {author} {\bibfnamefont {S.}~\bibnamefont
  {Torquato}},\ }\bibfield  {title} {\bibinfo {title} {Can exotic disordered
  {\textquotedblleft}stealthy{\textquotedblright} particle configurations
  tolerate arbitrarily large holes?},\ }\href
  {https://doi.org/10.1039/c7sm01028a} {\bibfield  {journal} {\bibinfo
  {journal} {Soft Matter}\ }\textbf {\bibinfo {volume} {13}},\ \bibinfo {pages}
  {6197{\textendash}6207} (\bibinfo {year} {2017})}\BibitemShut {NoStop}%
\bibitem [{\citenamefont {Raj}\ \emph {et~al.}(2025)\citenamefont {Raj},
  \citenamefont {Sun}, \citenamefont {Maher}, \citenamefont {Newhall},\ and\
  \citenamefont {Porter}}]{raj2025}%
  \BibitemOpen
  \bibfield  {author} {\bibinfo {author} {\bibfnamefont {J.~V.}\ \bibnamefont
  {Raj}}, \bibinfo {author} {\bibfnamefont {X.}~\bibnamefont {Sun}}, \bibinfo
  {author} {\bibfnamefont {C.~E.}\ \bibnamefont {Maher}}, \bibinfo {author}
  {\bibfnamefont {K.~A.}\ \bibnamefont {Newhall}},\ and\ \bibinfo {author}
  {\bibfnamefont {M.~A.}\ \bibnamefont {Porter}},\ }\href@noop {} {\bibinfo
  {title} {Local geometric and transport properties of networks that are
  generated from hyperuniform point patterns}} (\bibinfo {year} {2025}),\
  \Eprint {https://arxiv.org/abs/2511.21082} {arXiv:2511.21082} \BibitemShut
  {NoStop}%
\bibitem [{\citenamefont {Carlevaro}(2026{\natexlab{a}})}]{hyperuniform2d2026}%
  \BibitemOpen
  \bibfield  {author} {\bibinfo {author} {\bibfnamefont {C.~M.}\ \bibnamefont
  {Carlevaro}},\ }\href {https://doi.org/10.5281/zenodo.25459186} {\bibinfo
  {title} {{hyperuniform2D}}} (\bibinfo {year}
  {2026}{\natexlab{a}})\BibitemShut {NoStop}%
\bibitem [{\citenamefont {Reith}\ \emph {et~al.}(2003)\citenamefont {Reith},
  \citenamefont {P{\"u}tz},\ and\ \citenamefont
  {M{\"u}ller{-}Plathe}}]{reith2003}%
  \BibitemOpen
  \bibfield  {author} {\bibinfo {author} {\bibfnamefont {D.}~\bibnamefont
  {Reith}}, \bibinfo {author} {\bibfnamefont {M.}~\bibnamefont {P{\"u}tz}},\
  and\ \bibinfo {author} {\bibfnamefont {F.}~\bibnamefont
  {M{\"u}ller{-}Plathe}},\ }\bibfield  {title} {\bibinfo {title} {Deriving
  effective mesoscale potentials from atomistic simulations},\ }\href
  {https://doi.org/10.1002/jcc.10307} {\bibfield  {journal} {\bibinfo
  {journal} {J. Comput. Chem.}\ }\textbf {\bibinfo {volume} {24}},\ \bibinfo
  {pages} {1624{\textendash}1636} (\bibinfo {year} {2003})}\BibitemShut
  {NoStop}%
\bibitem [{\citenamefont {Lyubartsev}\ and\ \citenamefont
  {Laaksonen}(1995)}]{lyubartsev1995}%
  \BibitemOpen
  \bibfield  {author} {\bibinfo {author} {\bibfnamefont {A.~P.}\ \bibnamefont
  {Lyubartsev}}\ and\ \bibinfo {author} {\bibfnamefont {A.}~\bibnamefont
  {Laaksonen}},\ }\bibfield  {title} {\bibinfo {title} {Calculation of
  effective interaction potentials from radial distribution functions: A
  reverse {Monte Carlo} approach},\ }\href
  {https://doi.org/10.1103/physreve.52.3730} {\bibfield  {journal} {\bibinfo
  {journal} {Phys. Rev. E}\ }\textbf {\bibinfo {volume} {52}},\ \bibinfo
  {pages} {3730{\textendash}3737} (\bibinfo {year} {1995})}\BibitemShut
  {NoStop}%
\bibitem [{\citenamefont {Edelsbrunner}\ and\ \citenamefont
  {Harer}(2010)}]{edelsbrunner2010}%
  \BibitemOpen
  \bibfield  {author} {\bibinfo {author} {\bibfnamefont {H.}~\bibnamefont
  {Edelsbrunner}}\ and\ \bibinfo {author} {\bibfnamefont {J.~L.}\ \bibnamefont
  {Harer}},\ }\href {https://doi.org/10.1090/mbk/069} {\emph {\bibinfo {title}
  {Computational Topology: An Introduction}}}\ (\bibinfo  {publisher} {American
  Mathematical Society},\ \bibinfo {address} {Providence, RI},\ \bibinfo {year}
  {2010})\BibitemShut {NoStop}%
\bibitem [{\citenamefont {Hiraoka}\ \emph {et~al.}(2016)\citenamefont
  {Hiraoka}, \citenamefont {Nakamura}, \citenamefont {Hirata}, \citenamefont
  {Escolar}, \citenamefont {Matsue},\ and\ \citenamefont
  {Nishiura}}]{hiraoka2016}%
  \BibitemOpen
  \bibfield  {author} {\bibinfo {author} {\bibfnamefont {Y.}~\bibnamefont
  {Hiraoka}}, \bibinfo {author} {\bibfnamefont {T.}~\bibnamefont {Nakamura}},
  \bibinfo {author} {\bibfnamefont {A.}~\bibnamefont {Hirata}}, \bibinfo
  {author} {\bibfnamefont {E.~G.}\ \bibnamefont {Escolar}}, \bibinfo {author}
  {\bibfnamefont {K.}~\bibnamefont {Matsue}},\ and\ \bibinfo {author}
  {\bibfnamefont {Y.}~\bibnamefont {Nishiura}},\ }\bibfield  {title} {\bibinfo
  {title} {Hierarchical structures of amorphous solids characterized by
  persistent homology},\ }\href {https://doi.org/10.1073/pnas.1520877113}
  {\bibfield  {journal} {\bibinfo  {journal} {Proc. Natl. Acad. Sci. U.S.A.}\
  }\textbf {\bibinfo {volume} {113}},\ \bibinfo {pages} {7035{\textendash}7040}
  (\bibinfo {year} {2016})}\BibitemShut {NoStop}%
\bibitem [{\citenamefont {Kramar}\ \emph {et~al.}(2013)\citenamefont {Kramar},
  \citenamefont {Goullet}, \citenamefont {Kondic},\ and\ \citenamefont
  {Mischaikow}}]{kramar2013}%
  \BibitemOpen
  \bibfield  {author} {\bibinfo {author} {\bibfnamefont {M.}~\bibnamefont
  {Kramar}}, \bibinfo {author} {\bibfnamefont {A.}~\bibnamefont {Goullet}},
  \bibinfo {author} {\bibfnamefont {L.}~\bibnamefont {Kondic}},\ and\ \bibinfo
  {author} {\bibfnamefont {K.}~\bibnamefont {Mischaikow}},\ }\bibfield  {title}
  {\bibinfo {title} {Persistence of force networks in compressed granular
  media},\ }\href {https://doi.org/10.1103/physreve.87.042207} {\bibfield
  {journal} {\bibinfo  {journal} {Phys. Rev. E}\ }\textbf {\bibinfo {volume}
  {87}},\ \bibinfo {pages} {{042207}} (\bibinfo {year} {2013})}\BibitemShut
  {NoStop}%
\bibitem [{\citenamefont {Pugnaloni}\ \emph {et~al.}(2016)\citenamefont
  {Pugnaloni}, \citenamefont {Carlevaro}, \citenamefont {Kram{\'a}r},
  \citenamefont {Mischaikow},\ and\ \citenamefont {Kondic}}]{pugnaloni2016}%
  \BibitemOpen
  \bibfield  {author} {\bibinfo {author} {\bibfnamefont {L.~A.}\ \bibnamefont
  {Pugnaloni}}, \bibinfo {author} {\bibfnamefont {C.~M.}\ \bibnamefont
  {Carlevaro}}, \bibinfo {author} {\bibfnamefont {M.}~\bibnamefont
  {Kram{\'a}r}}, \bibinfo {author} {\bibfnamefont {K.}~\bibnamefont
  {Mischaikow}},\ and\ \bibinfo {author} {\bibfnamefont {L.}~\bibnamefont
  {Kondic}},\ }\bibfield  {title} {\bibinfo {title} {Structure of force
  networks in tapped particulate systems of disks and pentagons. {I}. clusters
  and loops},\ }\href {https://doi.org/10.1103/physreve.93.062902} {\bibfield
  {journal} {\bibinfo  {journal} {Phys. Rev. E}\ }\textbf {\bibinfo {volume}
  {93}},\ \bibinfo {pages} {{062902}} (\bibinfo {year} {2016})}\BibitemShut
  {NoStop}%
\bibitem [{\citenamefont {Kondic}\ \emph {et~al.}(2016)\citenamefont {Kondic},
  \citenamefont {Kram{\'a}r}, \citenamefont {Pugnaloni}, \citenamefont
  {Carlevaro},\ and\ \citenamefont {Mischaikow}}]{kondic2016}%
  \BibitemOpen
  \bibfield  {author} {\bibinfo {author} {\bibfnamefont {L.}~\bibnamefont
  {Kondic}}, \bibinfo {author} {\bibfnamefont {M.}~\bibnamefont {Kram{\'a}r}},
  \bibinfo {author} {\bibfnamefont {L.~A.}\ \bibnamefont {Pugnaloni}}, \bibinfo
  {author} {\bibfnamefont {C.~M.}\ \bibnamefont {Carlevaro}},\ and\ \bibinfo
  {author} {\bibfnamefont {K.}~\bibnamefont {Mischaikow}},\ }\bibfield  {title}
  {\bibinfo {title} {Structure of force networks in tapped particulate systems
  of disks and pentagons. {II}. persistence analysis},\ }\href
  {https://doi.org/10.1103/physreve.93.062903} {\bibfield  {journal} {\bibinfo
  {journal} {Phys. Rev. E}\ }\textbf {\bibinfo {volume} {93}},\ \bibinfo
  {pages} {{062903}} (\bibinfo {year} {2016})}\BibitemShut {NoStop}%
\bibitem [{\citenamefont {Basak}\ \emph {et~al.}(2021)\citenamefont {Basak},
  \citenamefont {Carlevaro}, \citenamefont {Kozlowski}, \citenamefont {Cheng},
  \citenamefont {Pugnaloni}, \citenamefont {Kram{\'a}r}, \citenamefont {Zheng},
  \citenamefont {Socolar},\ and\ \citenamefont {Kondic}}]{basak2021}%
  \BibitemOpen
  \bibfield  {author} {\bibinfo {author} {\bibfnamefont {R.}~\bibnamefont
  {Basak}}, \bibinfo {author} {\bibfnamefont {C.~M.}\ \bibnamefont
  {Carlevaro}}, \bibinfo {author} {\bibfnamefont {R.}~\bibnamefont
  {Kozlowski}}, \bibinfo {author} {\bibfnamefont {C.}~\bibnamefont {Cheng}},
  \bibinfo {author} {\bibfnamefont {L.~A.}\ \bibnamefont {Pugnaloni}}, \bibinfo
  {author} {\bibfnamefont {M.}~\bibnamefont {Kram{\'a}r}}, \bibinfo {author}
  {\bibfnamefont {H.}~\bibnamefont {Zheng}}, \bibinfo {author} {\bibfnamefont
  {J.~E.~S.}\ \bibnamefont {Socolar}},\ and\ \bibinfo {author} {\bibfnamefont
  {L.}~\bibnamefont {Kondic}},\ }\bibfield  {title} {\bibinfo {title} {Two
  approaches to quantification of force networks in particulate systems},\
  }\href {https://doi.org/10.1061/(asce)em.1943-7889.0002003} {\bibfield
  {journal} {\bibinfo  {journal} {J. Eng. Mech.}\ }\textbf {\bibinfo {volume}
  {147}},\ \bibinfo {pages} {{04021100}} (\bibinfo {year} {2021})}\BibitemShut
  {NoStop}%
\bibitem [{\citenamefont {Basak}\ \emph {et~al.}(2023)\citenamefont {Basak},
  \citenamefont {Kozlowski}, \citenamefont {Pugnaloni}, \citenamefont {Kramar},
  \citenamefont {Socolar}, \citenamefont {Carlevaro},\ and\ \citenamefont
  {Kondic}}]{basak2023}%
  \BibitemOpen
  \bibfield  {author} {\bibinfo {author} {\bibfnamefont {R.}~\bibnamefont
  {Basak}}, \bibinfo {author} {\bibfnamefont {R.}~\bibnamefont {Kozlowski}},
  \bibinfo {author} {\bibfnamefont {L.~A.}\ \bibnamefont {Pugnaloni}}, \bibinfo
  {author} {\bibfnamefont {M.}~\bibnamefont {Kramar}}, \bibinfo {author}
  {\bibfnamefont {J.~E.~S.}\ \bibnamefont {Socolar}}, \bibinfo {author}
  {\bibfnamefont {C.~M.}\ \bibnamefont {Carlevaro}},\ and\ \bibinfo {author}
  {\bibfnamefont {L.}~\bibnamefont {Kondic}},\ }\bibfield  {title} {\bibinfo
  {title} {Evolution of force networks during stick-slip motion of an intruder
  in a granular material: Topological measures extracted from experimental
  data},\ }\href {https://doi.org/10.1103/physreve.108.054903} {\bibfield
  {journal} {\bibinfo  {journal} {Phys. Rev. E}\ }\textbf {\bibinfo {volume}
  {108}},\ \bibinfo {pages} {{054903}} (\bibinfo {year} {2023})}\BibitemShut
  {NoStop}%
\bibitem [{\citenamefont {Cohen-Steiner}\ \emph {et~al.}(2006)\citenamefont
  {Cohen-Steiner}, \citenamefont {Edelsbrunner},\ and\ \citenamefont
  {Harer}}]{cohenStainer2007}%
  \BibitemOpen
  \bibfield  {author} {\bibinfo {author} {\bibfnamefont {D.}~\bibnamefont
  {Cohen-Steiner}}, \bibinfo {author} {\bibfnamefont {H.}~\bibnamefont
  {Edelsbrunner}},\ and\ \bibinfo {author} {\bibfnamefont {J.}~\bibnamefont
  {Harer}},\ }\bibfield  {title} {\bibinfo {title} {Stability of persistence
  diagrams},\ }\href {https://doi.org/10.1007/s00454-006-1276-5} {\bibfield
  {journal} {\bibinfo  {journal} {Discrete Comput. Geom.}\ }\textbf {\bibinfo
  {volume} {37}},\ \bibinfo {pages} {103{\textendash}120} (\bibinfo {year}
  {2006})}\BibitemShut {NoStop}%
\bibitem [{\citenamefont {Smirnov}\ and\ \citenamefont
  {Shpigun}(2015)}]{smirnov2015}%
  \BibitemOpen
  \bibfield  {author} {\bibinfo {author} {\bibfnamefont {K.~N.}\ \bibnamefont
  {Smirnov}}\ and\ \bibinfo {author} {\bibfnamefont {O.~A.}\ \bibnamefont
  {Shpigun}},\ }\bibfield  {title} {\bibinfo {title} {Transverse dispersion in
  ordered pillar arrays as a {Markov} chain: Extension of the {Galton}-board
  model},\ }\href {https://doi.org/10.1016/j.chroma.2014.11.065} {\bibfield
  {journal} {\bibinfo  {journal} {J. Chromatogr. A}\ }\textbf {\bibinfo
  {volume} {1375}},\ \bibinfo {pages} {27{\textendash}32} (\bibinfo {year}
  {2015})}\BibitemShut {NoStop}%
\bibitem [{\citenamefont {Danckwerts}(1952)}]{danckwerts1952}%
  \BibitemOpen
  \bibfield  {author} {\bibinfo {author} {\bibfnamefont {P.~V.}\ \bibnamefont
  {Danckwerts}},\ }\bibfield  {title} {\bibinfo {title} {The definition and
  measurement of some characteristics of mixtures},\ }\href
  {https://doi.org/10.1007/bf03184936} {\bibfield  {journal} {\bibinfo
  {journal} {Appl. Sci. Res.}\ }\textbf {\bibinfo {volume} {3}},\ \bibinfo
  {pages} {279{\textendash}296} (\bibinfo {year} {1952})}\BibitemShut {NoStop}%
\bibitem [{\citenamefont
  {Carlevaro}(2026{\natexlab{b}})}]{carlevaro2026arrays}%
  \BibitemOpen
  \bibfield  {author} {\bibinfo {author} {\bibfnamefont {C.~M.}\ \bibnamefont
  {Carlevaro}},\ }\href {https://doi.org/10.5281/zenodo.25671139} {\bibinfo
  {title} {Obstacle arrays for ``{F}alling grains feel the local order of
  obstacles, not their hyperuniformity''. {V}ersion 1.0.0}} (\bibinfo {year}
  {2026}{\natexlab{b}})\BibitemShut {NoStop}%
\bibitem [{\citenamefont {Carlevaro}(2027)}]{carlevaro2027code}%
  \BibitemOpen
  \bibfield  {author} {\bibinfo {author} {\bibfnamefont {C.~M.}\ \bibnamefont
  {Carlevaro}},\ }\href {https://doi.org/10.5281/zenodo.25953722} {\bibinfo
  {title} {galton-hyperuniform: simulations of grains falling through ordered,
  disordered and hyperuniform arrays of obstacles. {V}ersion 1.1.0}} (\bibinfo
  {year} {2027})\BibitemShut {NoStop}%
\bibitem [{\citenamefont {Carlevaro}(2026{\natexlab{c}})}]{carlevaro2026p2d}%
  \BibitemOpen
  \bibfield  {author} {\bibinfo {author} {\bibfnamefont {C.~M.}\ \bibnamefont
  {Carlevaro}},\ }\href {https://doi.org/10.5281/zenodo.25106487} {\bibinfo
  {title} {{persistence2D}: persistent homology of the free space of
  two-dimensional binary maps}} (\bibinfo {year}
  {2026}{\natexlab{c}})\BibitemShut {NoStop}%
\end{thebibliography}%

\end{document}